\documentclass[11pt,a4paper]{article}
\usepackage[T1]{fontenc}
\usepackage{lmodern}
\usepackage[margin=27mm]{geometry}
\usepackage{microtype}
\usepackage{xcolor}
\usepackage{amsmath,amssymb,mathtools,amsthm}
\usepackage[hidelinks,pdfencoding=auto,hypertexnames=false]{hyperref}
\hypersetup{pdftitle={Charged Sectors and Entropy in QFT},
  pdfauthor={Roberto Longo and Paolo Palumbo}}

\newtheorem{proposition}{Proposition}[section]
\newtheorem{corollary}[proposition]{Corollary}
\makeatletter
\renewcommand\@seccntformat[1]{\csname the#1\endcsname.\quad}
\makeatother
\allowdisplaybreaks[2]
\title{On charged sectors and entropy in QFT}
\author{Roberto Longo\thanks{\href{mailto:longo@mat.uniroma2.it}{\texttt{longo@mat.uniroma2.it}}}\\
  \small Dipartimento di Matematica, Università di Roma Tor Vergata\\
  \small Via della Ricerca Scientifica, 1, I-00133 Roma, Italy
  \and Paolo Palumbo\thanks{\href{mailto:paolo.palumbo@unina.it}{\texttt{paolo.palumbo@unina.it}}}\\
  \small Dipartimento di Fisica ``E. Pancini'', Università di Napoli Federico II\\
  \small I-80126 Napoli, Italy\\
  \small INFN, Sezione di Napoli, Complesso Universitario di Monte S. Angelo\\
  \small Via Cintia Edificio 6, 80126 Napoli, Italy}
\date{December 3, 2026}

\begin{document}
\maketitle

\begin{abstract}
We extend the crossed-product construction in algebraic quantum field theory to finite-statistics charged sectors, which we are here described as bimodules over a type III observable factor. For a finite-index endomorphism $\rho$, Izumi's canonical extension identifies the charged modular density in the same continuous core as the vacuum density. At conjugation-symmetric normalization, the common semifinite trace assigns the charged spectral projection $d(\rho)$ times the mass of its vacuum counterpart, where $d(\rho)$ is the statistical dimension. The same factor relates the partition functions throughout their common domain of convergence. The corresponding Gibbs entropy difference is $\log d(\rho)$, or half the logarithm of the minimal index. We give an explicit finite-trace realization using the logarithm of the core density as a positive Gibbs generator and describe how the comparison applies to the lifted modular Hamiltonian on common spectral windows. For a Rindler wedge, the geometrically normalized charged boost fixes the scalar ambiguity in the sector Hamiltonian.
\end{abstract}

\section{Introduction}\label{sec:intro}

Crossed products provide an operator-algebraic framework for incorporating observer degrees of freedom and imposing a time-translation constraint in Quantum Field Theory (QFT) \cite{ref:4,ref:34}. Tomita--Takesaki theory assigns a canonical modular automorphism group to a von Neumann algebra equipped with a faithful normal state \cite{ref:32}. The crossed product by this group is the continuous core. It carries a faithful normal semifinite trace, which allows one to assign entropy to states with densities relative to that trace. For a type $\mathrm{III}_1$ factor, the core is a type $\mathrm{II}_\infty$ factor.

We ask how this construction extends from the vacuum sector to charged superselection sectors in the Doplicher--Haag--Roberts (DHR) framework \cite{ref:8}, which can also be generalized to curved spacetimes \cite{ref:12}. We describe a localized endomorphism $\rho$ as a bimodule, with its charged left action and the vacuum right action. This common right action lets us compare the sector and vacuum modular densities in a single core. Using the same trace and spectral window, we obtain the partition-function ratio $d(\rho)$ at conjugation-symmetric normalization and the entropy difference $\log d(\rho)$. In the DHR setting, the square of the statistical dimension is the minimal index of the associated inclusion \cite{ref:19}. We also track the effect of scalar shifts in the charged modular generator.

Section~\ref{sec:physical} reviews the observer-clock construction and the role of relational time. Section~\ref{sec:trace} derives the core trace formula for spectral functions and introduces modular Hamiltonians for finite-index bimodules. Section~\ref{sec:core} compares the charged and vacuum Gibbs states on a common core and applies the construction to a Rindler wedge. Section~\ref{sec:conclusion} summarizes the result and discusses possible extensions.

\section{Physical background}\label{sec:physical}

The crossed-product constructions of \cite{ref:4,ref:34} relate the Hamiltonian constraint to an observer's clock. In a model with a single time-translation constraint, physical states formally satisfy $H\Psi=0$. The problem of time is to recover dynamical predictions from this stationary description. The thermal time hypothesis associates evolution with the modular flow of a state \cite{ref:6}. The Page--Wootters construction recovers time evolution from correlations between a system and a clock \cite{ref:28}. Quantum reference frames provide a related operator-algebraic description \cite{ref:7,ref:10}.

For Page--Wootters evolution, let $\mathcal H=\mathcal H_C\otimes\mathcal H_S$ be the kinematical Hilbert space of a noninteracting clock and system. In units with $\hbar=1$, the ideal clock has $\mathcal H_C=L^2(\mathbb R)$, time observable $T$ given by multiplication by $t$, and Hamiltonian $H_C=-i\,d/dt$. Its generalized time eigenvectors satisfy
\[
  T\psi_t=t\psi_t,\qquad
  \psi_t=e^{-itH_C}\psi_0,\qquad
  \langle\psi_t,\psi_{t'}\rangle=\delta(t-t').
\]
Writing $\Psi(t)=(\langle\psi_t|\otimes\mathbf 1)\Psi$ for the conditional system wavefunction, we obtain
\begin{equation}
  (H_C\otimes\mathbf 1+\mathbf 1\otimes H_S)\Psi=0,
  \qquad i\frac{d}{dt}\Psi(t)=H_S\Psi(t).
  \tag{1}\label{eq:1}
\end{equation}
The solution $\Psi(t)=e^{-itH_S}\Psi(0)$ is Schrödinger evolution relative to the clock reading. Its norm is constant in $t$, so a nonzero solution is distributional in the ideal-clock model. Group averaging provides a physical inner product \cite[Appendix B]{ref:4}.

The ideal clock satisfies the Weyl form of the canonical commutation relations. The unitary group generated by $T$ translates the spectrum of $H_C$, which therefore extends over the real line. A clock with a semibounded Hamiltonian can be described by a covariant positive operator-valued measure for time. Its generalized time states may overlap \cite{ref:7}.

Let $M$ be a von Neumann algebra with a cyclic and separating unit vector $\Omega$, let $\omega=\langle\Omega,\cdot\,\Omega\rangle$, and let $\sigma^\omega$ be its modular automorphism group. For the vacuum of a Rindler wedge, the Bisognano--Wichmann theorem identifies the modular group with the Lorentz boosts that preserve the wedge \cite{ref:3}. Along a uniformly accelerated trajectory, the boost rapidity is proportional to the observer's proper time. The modular group supplies the field evolution after the corresponding rescaling and choice of orientation.

The ideal clock gives an operator-algebraic realization of the time-translation constraint. Write $(\lambda(s)\xi)(t)=\xi(t-s)$ for left translation on $L^2(\mathbb R)$. The crossed product has the fixed-point realization \cite{ref:10}
\begin{equation}
  M\rtimes_{\sigma^\omega}\mathbb R
  \simeq \bigl(M\,\bar\otimes\,B(L^2(\mathbb R))\bigr)^{\sigma^\omega\otimes\operatorname{Ad}\lambda}.
  \tag{2}\label{eq:2}
\end{equation}
The joint action is implemented by $\Delta_\Omega^{is}\otimes\lambda(s)=e^{-isH_{\mathrm{tot}}}$, where
\[
  H_{\mathrm{tot}}=-\log\Delta_\Omega\otimes\mathbf 1+\mathbf 1\otimes H_C.
\]
The fixed points are the bounded observables invariant under this action. They are generated by the multiplication operators $(\pi(x)\xi)(t)=\sigma_t^\omega(x)\xi(t)$ for $x\in M$ and the translations $\mathbf 1\otimes\lambda(-s)$. The unitary $(Q\xi)(t)=\Delta_\Omega^{it}\xi(-t)$ carries these generators to $x\otimes\mathbf 1$ and $\Delta_\Omega^{is}\otimes\lambda(s)$, respectively. We use this latter representation below.

In the de Sitter construction of \cite{ref:4}, the static-patch dynamics acts on the fields and a clock provides the observer's reference for that dynamics. The full clock gives a type $\mathrm{II}_\infty$ crossed product. Restricting the clock energy to nonnegative values gives a projection of finite trace and a type $\mathrm{II}_1$ corner. As a result, taking the crossed product overcomes the original limitation where only relative entropies were well-defined \cite{ref:17}, enabling a proper definition of entropy. For suitable semiclassical states, the entropy on that corner agrees with generalized entropy up to a state-independent constant. The spectral corners studied below are defined from the modular densities in the core.

\section{The trace on the crossed product}
\label{sec:trace}

Let \(M\) be a von Neumann algebra on a Hilbert space \(\mathcal H\), and let \(\alpha\) be a pointwise weakly continuous action of a locally compact group \(G\) on \(M\). Fix a left Haar measure on \(G\). If a unitary representation \(U\) on \(\mathcal H\) implements \(\alpha\), the crossed product \(M\rtimes_\alpha G\) is the von Neumann algebra on \(\mathcal H\otimes L^2(G)\) generated by \(x\otimes 1\), \(x\in M\), and \(U(g)\otimes\lambda(g)\), \(g\in G\), where \(\lambda\) is the left regular representation. A different implementation \(U_1\) gives a canonically isomorphic crossed product. The isomorphism fixes the embedded copy of \(M\) and maps \(U(g)\otimes\lambda(g)\) to \(U_1(g)\otimes\lambda(g)\).

Suppose that \(\Omega\in\mathcal H\) is cyclic and separating for \(M\). Write \(\omega(x)=\langle\Omega,x\Omega\rangle\) for the corresponding faithful normal positive functional, \(\sigma^\omega\) for its modular automorphism group, and \(\Delta_\Omega\) for its modular operator. The continuous core \(M^{\mathrm c}=M\rtimes_{\sigma^\omega}\mathbb R\) is generated by \(M\otimes 1\) and \(V(t)=\Delta_\Omega^{it}\otimes\lambda(t)\) for \(t\in\mathbb R\). We identify \(M\) with its embedded copy. Our convention for the dual action is
\begin{equation*}
  \theta_s(V(t))=e^{ist}V(t),\qquad \theta_s(x)=x\quad (x\in M).
  \tag{3}\label{eq:3}
\end{equation*}
With Lebesgue measure in this parametrization, the operator-valued weight \(T\) has values in the extended positive part of \(M\) and is given by
\[
  T(x)=\int_{\mathbb R}\theta_s(x)\,ds,\qquad x\in(M^{\mathrm c})_+.
\]
For a faithful normal positive functional \(\phi\) on \(M\), let \(\widehat\phi=\phi\circ T\) be its dual weight. The canonical faithful normal semifinite trace \(\tau\) is characterized by \((D\widehat\omega:D\tau)_t=V(t)\). Let \(A_\phi\) be the positive density of \(\widehat\phi\) with respect to \(\tau\), affiliated with \(M^{\mathrm c}\). Then
\begin{equation*}
  \begin{aligned}
    A_\phi^{it}&=(D\widehat\phi:D\tau)_t=(D\phi:D\omega)_t V(t),\\
    \widehat\phi(x)&=\tau\bigl(A_\phi^{1/2}xA_\phi^{1/2}\bigr)
    \quad (x\in(M^{\mathrm c})_+).
  \end{aligned}
  \tag{4}\label{eq:4}
\end{equation*}
The trace expression is understood in the extended-weight sense. The cocycle formula follows from the chain rule and the identity \((D\widehat\phi:D\widehat\omega)_t=(D\phi:D\omega)_t\) on the embedded copy of \(M\). If \(\omega'\) is the vector functional of \(\Omega\) on \(M'\), the spatial cocycle formula gives
\begin{equation*}
  A_\phi^{it}=\Delta_M(\phi/\omega')^{it}\otimes\lambda(t).
  \tag{5}\label{eq:5}
\end{equation*}
Under the canonical identification of the crossed products for \(\sigma^\phi\) and \(\sigma^\omega\), the respective implementing unitaries are related by the Connes cocycle in \eqref{eq:4}. Thus both descriptions give the same dual action, operator-valued weight, and trace. Equations~\eqref{eq:3} and \eqref{eq:4} give \(\theta_s(A_\phi)=e^sA_\phi\) and \(\tau\circ\theta_s=e^s\tau\) \cite{ref:4,ref:14}.

\subsection{Spectral trace formula}
\label{sec:spectral-trace}

Write \(L_\phi=\log A_\phi\), so \(\theta_s(L_\phi)=L_\phi+s\). For a nonnegative Borel function \(f\), functional calculus and translation invariance of Lebesgue measure give
\begin{align*}
  T\bigl(A_\phi^{-1}f(L_\phi)\bigr)
  &=\int_{\mathbb R} e^{-(L_\phi+s)} f(L_\phi+s)\,ds\\
  &=\left(\int_{\mathbb R} e^{-q} f(q)\,dq\right)1.
\end{align*}
These identities hold in the extended positive part. Since \(A_\phi\) commutes with \(f(L_\phi)\), applying \(\widehat\phi\) to \(A_\phi^{-1}f(L_\phi)\) yields
\begin{equation*}
  \tau\bigl(f(L_\phi)\bigr)=\phi(1)\int_{\mathbb R}e^{-q}f(q)\,dq.
  \tag{6}\label{eq:6}
\end{equation*}
In particular, \(E_\phi=\mathbf 1_{[0,\infty)}(L_\phi)\) has finite trace \(\tau(E_\phi)=\phi(1)\). The restriction of \(\widehat\phi\) to \(E_\phi M^{\mathrm c}E_\phi\) has infinite mass, since \(\widehat\phi(E_\phi)=\tau(E_\phi A_\phi)=\phi(1)\int_0^\infty dq\).

For completeness, the trace also has a Fourier formula on a class of test operators. Let \(b(q)=\sum_j b_j(q)x_j\) be a finite sum with \(x_j\in M\) and \(b_j\in C_c^\infty(\mathbb R)\). With the convention
\[
  a(t)=\int_{\mathbb R}b(q)e^{iqt}\,dq,
  \qquad
  X=\frac{1}{2\pi}\int_{\mathbb R}a(t)V(t)\,dt,
\]
functional calculus gives \(X=\sum_j x_j b_j(-L_\omega)\). For \(x\in M_+\) and \(f\in C_c^\infty(\mathbb R)\) nonnegative, the trace of \(x f(L_\omega)\) is
\[
  \tau\bigl(x f(L_\omega)\bigr)
  =\widehat\omega\bigl(g(L_\omega)^{1/2}xg(L_\omega)^{1/2}\bigr),
  \qquad g(q)=e^{-q}f(q).
\]
To evaluate the dual weight, integrate the dual action and take the vector expectation in \(\Omega\otimes\Psi\), where \(\Psi\in L^2(\mathbb R)\) is a unit vector. Since \(\Delta_\Omega^{it}\Omega=\Omega\), each integrand is \(\omega(x)\langle\Psi,g(P_\lambda+s)\Psi\rangle\), where \(\lambda(t)=e^{itP_\lambda}\). Integrating by the spectral theorem yields \(\omega(x)\int_{\mathbb R} e^{-q}f(q)\,dq\). By linearity and the change of variable \(q\mapsto -q\),
\[
  \tau(X)=\omega\bigl(a(-i)\bigr)
         =\int_{\mathbb R}e^q\omega\bigl(b(q)\bigr)\,dq.
\]

The Araki relative entropy of faithful normal states \(\phi\) and \(\omega\) on \(M\) can be expressed in terms of the core density \(A_\phi\) and the Haagerup functional \(\operatorname{tr}\) on \(L^1(M)\). The pairing is \(\operatorname{tr}(A_\phi x)=\phi(x)\) for \(x\in M\). If \(u_t=(D\phi:D\omega)_t\) and \(S(\phi\|\omega)\) is finite, then
\begin{equation*}
  S(\phi\|\omega)=-i\left.\frac{d}{dt}\operatorname{tr}(A_\phi u_t)\right|_{t=0}.
  \tag{7}\label{eq:7}
\end{equation*}
To derive \eqref{eq:7}, let \(\Phi\) implement \(\phi\) in the natural cone. Write \(\phi'\) for the vector state of \(\Phi\) on \(M'\) and \(D_{\omega,\phi}\) for the spatial derivative \(\Delta_M(\omega/\phi')\). Since \(\Delta_M(\phi/\phi')\) fixes \(\Phi\), the spatial cocycle identity gives \(\phi(u_t)=\langle\Phi,D_{\omega,\phi}^{-it}\Phi\rangle\). The positive part of \(\log D_{\omega,\phi}\) is integrable against the spectral measure of \(\Phi\), since \(\|D_{\omega,\phi}^{1/2}\Phi\|^2=\omega(1)=1\). Finiteness of the relative entropy gives integrability of its negative part. Differentiating therefore gives the Araki expression \(-\langle\Phi,\log D_{\omega,\phi}\,\Phi\rangle\), with the logarithm understood as a quadratic form. The spectral expression also covers infinite relative entropy \cite{ref:1,ref:14}. For every nonzero \(x\in M_+\), \(T(x)=\int_{\mathbb R}x\,ds\) and \(\widehat\phi(x)=+\infty\). The finite derivative in \eqref{eq:7} uses the Haagerup pairing.

A notion of R\'enyi relative entropy can also be introduced \cite{ref:11}, but we shall mostly focus on von Neumann-Segal entropy.

\subsection{Gibbs states and R\'enyi entropy}
\label{sec:gibbs}

Fix a reference inverse temperature $\beta_0>0$. On the finite-trace corner
$E_\phi M^{\mathrm c}E_\phi$, with $E_\phi=\mathbf{1}_{[0,\infty)}(L_\phi)$,
use the nonnegative Gibbs generator obtained by restricting
$G_\phi=\beta_0^{-1}L_\phi$ to the range of $E_\phi$. With respect to the
restriction of the core trace $\tau$, equation~\eqref{eq:6} gives
\begin{equation}
  Z_\phi(\beta)
  =\tau\bigl(E_\phi e^{-\beta G_\phi}\bigr)
  =\phi(1)\int_0^\infty e^{-(1+\beta/\beta_0)q}\,dq
  =\frac{\phi(1)}{1+\beta/\beta_0},
  \qquad \beta> -\beta_0.
  \tag{8}\label{eq:8}
\end{equation}
For these values of $\beta$, the density
$D_{\phi,\beta}=Z_\phi(\beta)^{-1}E_\phi e^{-\beta G_\phi}$
defines a normal state on the corner. For $\alpha>0$, $\alpha\ne1$, and
$\alpha\beta> -\beta_0$, its R\'enyi entropy with respect to $\tau$ is \cite{ref:27}
\[
  S_{\alpha,\tau}(D_{\phi,\beta})
  =\frac{1}{1-\alpha}\log\tau(D_{\phi,\beta}^{\alpha})
  =\frac{\log Z_\phi(\alpha\beta)-\alpha\log Z_\phi(\beta)}{1-\alpha}.
\]
The limit as $\alpha\to1$ gives the von Neumann--Segal entropy
\begin{align}
  S_\tau(D_{\phi,\beta})
  &=-\tau(D_{\phi,\beta}\log D_{\phi,\beta}) \notag\\
  &=\log\phi(1)-\log(1+\beta/\beta_0)+\frac{\beta}{\beta_0+\beta}.
  \tag{9}\label{eq:9}
\end{align}
At $\beta=0$ the state is the normalized trace on the corner and
$S_\tau(D_{\phi,0})=\log\tau(E_\phi)$. Using the separately normalized
trace $\tau/\tau(E_\phi)$ to define entropy subtracts $\log\tau(E_\phi)$
from every value in~\eqref{eq:9}. To compare the trace-dependent terms
across sectors, we use one core trace and specify the projection for
each sector.

\subsection{Modular Hamiltonians and core Gibbs generators}
\label{sec:modular-hamiltonian}

For faithful normal semifinite weights $\omega$ on $M$ and $\varphi'$ on
$M'$, write $D=\Delta_M(\omega/\varphi')$ for the Connes spatial
derivative. It satisfies
\[
  \Delta_{M'}(\varphi'/\omega)=D^{-1}.
\]
Our convention for the modular automorphism groups is
\begin{equation}
  \left.\operatorname{Ad}D^{it}\right|_M=\sigma_t^\omega,
  \qquad
  \left.\operatorname{Ad}D^{-it}\right|_{M'}=\sigma_t^{\varphi'},
  \qquad t\in\mathbb R.
  \tag{10}\label{eq:10}
\end{equation}
The spatial derivative is covariant under unitary and antiunitary
transport. If $J\colon\mathcal H\to\mathcal K$ is unitary or antiunitary
and $j=\operatorname{Ad}J$, then
\[
  \Delta_{j(M)}\bigl((\omega\circ j^{-1})/(\varphi'\circ j^{-1})\bigr)
  =j\bigl(\Delta_M(\omega/\varphi')\bigr),
\]
where the transported weights are specified on the positive cones
of $j(M)$ and $j(M')$~\cite{ref:5}.

For fixed $\beta_0>0$, call a self-adjoint operator $K$ on $\mathcal H$ a
modular Hamiltonian for $M$ if there exists a faithful normal positive
functional $\omega$ on $M$ such that
\[
  e^{-it\beta_0 K}x e^{it\beta_0 K}=\sigma_t^\omega(x),
  \qquad x\in M,\quad t\in\mathbb R.
\]
Connes' spatial derivative theorem then provides a faithful normal
semifinite weight $\varphi'$ on $M'$ with
\begin{equation}
  e^{-\beta_0 K}=\Delta_M(\omega/\varphi').
  \tag{11}\label{eq:11}
\end{equation}
When $M$ is a factor, any two pairs of weights satisfying~\eqref{eq:11}
agree up to a common positive scale. The equality of the spatial
derivatives fixes their modular automorphism groups by~\eqref{eq:10}.
Weights with the same modular group on a factor differ by a scalar,
and equality of the spatial derivatives forces the two scale factors
to coincide. We may therefore define the \textit{dimension} of $K$ as
\[
  d(K)=\frac{\varphi'(1)}{\omega(1)},
\]
which is finite exactly when $\varphi'$ is bounded.

Represent $M\rtimes_{\sigma^\omega}\mathbb R$ using the implementation
$e^{-it\beta_0 K}$ of $\sigma_t^\omega$. In this representation,
$A_\omega^{it}=e^{-it\beta_0 K}\otimes\lambda(t)$, so the self-adjoint
lift defined by this unitary group with the same sign as in~\eqref{eq:11}
is $-\beta_0^{-1}L_\omega$. The positive corner Gibbs generator of the
preceding subsection uses $+\beta_0^{-1}L_\omega$; the reason why $K$ is nonpositive is that can view the condition $K \leq 0$ as equivalent to imposing the condition $H_C \geq 0$ on clock energies, after a unitary conjugation on the crossed product \cite{ref:4}. Its partition function
is determined by the mass of the functional defining the dual density.
For example, for $c>0$ the density $A_{c\omega}=cA_\omega$ gives
\begin{equation}
  Z_{c\omega}(\beta)
  =\tau\bigl(E_{c\omega}e^{-\beta G_{c\omega}}\bigr)
  =\frac{c\,\omega(1)}{1+\beta/\beta_0},
  \qquad \beta> -\beta_0.
  \tag{12}\label{eq:12}
\end{equation}
This computation uses the cutoff associated with $A_{c\omega}$.
The choice of dual density on the core fixes the numerator. The dimension
$d(K)$ is defined by the pair of spatial weights in~\eqref{eq:11}.
Relating these two quantities requires identifying the dual density
for the sector in question.

\subsection{Finite-index bimodules and modular Hamiltonians}
\label{sec:bimodules}

Bimodules provide a convenient description of the localized endomorphisms used in DHR theory \cite{ref:26}. An $M$--$M$ Hilbert bimodule $\rho=(\mathcal H_\rho,\ell_\rho,r_\rho)$ consists of a Hilbert space, a normal left representation $\ell_\rho$, and a commuting normal right antirepresentation $r_\rho$. For example, on $M_n(\mathbb C)$ with the Hilbert--Schmidt inner product, the left and right actions are multiplication on the corresponding sides. On the standard Hilbert space of a von Neumann algebra $M$ with modular conjugation $J$, the identity bimodule has actions $\ell(x)=x$ and $r(x)=Jx^*J$. An endomorphism $\rho\colon M\to M$ gives a bimodule on the same Hilbert space with
\[
  \ell_\rho(x)=\rho(x),\qquad r_\rho(x)=Jx^*J.
\]

Let $\overline{\mathcal H}_\rho$ be the conjugate Hilbert space. For an operator $T$ on $\mathcal H_\rho$, write $\overline T$ for the operator transported to $\overline{\mathcal H}_\rho$ by the canonical antiunitary. The conjugate bimodule $\overline\rho$ on $\overline{\mathcal H}_\rho$ has actions
\[
  \ell_{\overline\rho}(x)=\overline{r_\rho(x^*)},\qquad
  r_{\overline\rho}(x)=\overline{\ell_\rho(x^*)}.
\]

Suppose $M$ is a factor and $\rho$ has finite minimal index \cite{ref:16, ref:22}. The intrinsic dimension of the bimodule is \cite{ref:19,ref:23,ref:25}
\[
  d(\rho)= [r_\rho(M)' : \ell_\rho(M)]^{1/2}
          = [\ell_\rho(M)' : r_\rho(M)]^{1/2}.
\]
The bimodule endomorphism algebra $I_\rho=\ell_\rho(M)'\cap r_\rho(M)'$ is finite dimensional. Thus $\rho$ is a finite direct sum of irreducible bimodules, and $d(\rho)$ is the sum of their dimensions, counted with multiplicity.

Fix faithful normal states $\omega$ and $\phi$ on $M$ and an inverse modular temperature $\beta_0>0$. We call a selfadjoint operator $K_\rho$ a modular Hamiltonian for $\rho$ with respect to $(\omega,\phi)$ if, for $t\in\mathbb R$ and $x\in M$,
\begin{equation}
  \begin{aligned}
    \operatorname{Ad}(e^{-it\beta_0 K_\rho})(\ell_\rho(x))&=\ell_\rho(\sigma_t^\omega(x)),\\
    \operatorname{Ad}(e^{-it\beta_0 K_\rho})(r_\rho(x))&=r_\rho(\sigma_t^\phi(x)).
  \end{aligned}
  \tag{13}\label{eq:13}
\end{equation}
Let $E_\ell\colon r_\rho(M)'\to\ell_\rho(M)$ and $E_r\colon\ell_\rho(M)'\to r_\rho(M)$ be the minimal conditional expectations \cite{ref:16, ref:31}. Set
\[
  \omega_\ell=\omega\circ\ell_\rho^{-1},\quad
  \phi_r=\phi\circ r_\rho^{-1},\quad
  \eta_\ell=\omega_\ell\circ E_\ell,\quad
  \eta_r=\phi_r\circ E_r .
\]
The spatial derivatives for the two inclusions obey the duality relation for minimal expectations \cite[Eq.~(12)]{ref:23}
\begin{equation}
  D_\ell=\Delta_{r_\rho(M)'}(\eta_\ell/\phi_r),\qquad
  D_r=\Delta_{\ell_\rho(M)}(\omega_\ell/\eta_r),\qquad
  D_r=d(\rho)^2D_\ell .
  \tag{14}\label{eq:14}
\end{equation}
By Takesaki's theorem, the modular group of $\eta_\ell$ restricts to that of $\omega_\ell$. Equation~\eqref{eq:10} then shows that $D_\ell^{it}$ implements $\sigma_t^\omega$ on the left action. On the right action it implements $\sigma_{-t}^{\phi_r}$, which corresponds to $\sigma_t^\phi$ because $r_\rho$ reverses multiplication. The symmetrically normalized dimensionless generator is
\begin{equation}
  C_\rho(\omega,\phi)=-\log D_\ell-\log d(\rho)
                     =-\log D_r+\log d(\rho).
  \tag{15}\label{eq:15}
\end{equation}
The intertwiner property of the normalized evolution implies that $e^{-it C_\rho}$ commutes with $I_\rho$ and restricts to the corresponding normalized evolution on each summand \cite[Thms.~2.2--2.3]{ref:23}. If $K_\rho$ satisfies \eqref{eq:13}, then $e^{it C_\rho}e^{-it\beta_0 K_\rho}$ belongs to $I_\rho$. Since $e^{it C_\rho}$ commutes with this algebra, these unitaries form a strongly continuous one-parameter group. Its generator gives
\begin{equation}
  \beta_0 K_\rho=C_\rho+X_\rho,
  \qquad X_\rho=X_\rho^*\in I_\rho .
  \tag{16}\label{eq:16}
\end{equation}
For an irreducible bimodule, $X_\rho=\mu_\rho 1$ for some $\mu_\rho\in\mathbb R$. We call $\mu_\rho$ the dimensionless \textit{chemical potential} in this normalization. Its contribution to the energy generator is $\mu_\rho/\beta_0$, and its contribution to the Boltzmann factor at $\beta_0$ is $e^{-\mu_\rho}$.

\begin{proposition}
For a finite-index bimodule and a modular Hamiltonian as in \eqref{eq:13}, the dimension $d(K_\rho)$ defined in Section~\ref{sec:modular-hamiltonian} is finite and equals $d(\rho)\eta_r(e^{X_\rho})$.
\end{proposition}

\begin{proof}
The action of $D_r^{it}$ on $\ell_\rho(M)'$ is $\sigma_{-t}^{\eta_r}$. By \eqref{eq:15} and the intertwiner property, $X_\rho$ belongs to the centralizer of $\eta_r$. Define the faithful normal positive functional
\[
  \psi'(y)=d(\rho)\eta_r(e^{X_\rho/2}y e^{X_\rho/2}),
  \qquad y\in\ell_\rho(M)' .
\]
The spatial derivative for a centralizer perturbation of the denominator is
\[
  \Delta_{\ell_\rho(M)}(\omega_\ell/\psi')
   =d(\rho)^{-1}e^{-X_\rho}D_r=e^{-\beta_0 K_\rho}.
\]
Since $\omega_\ell(1)=1$, the dimension is $\psi'(1)=d(\rho)\eta_r(e^{X_\rho})$.
\end{proof}

\begin{proposition}
If $K_\rho$ is a modular Hamiltonian with respect to $(\omega,\phi)$, then $K_{\overline\rho}=-\overline{K_\rho}$ is a modular Hamiltonian for $\overline\rho$ with respect to $(\phi,\omega)$. Moreover,
\[
  C_{\overline\rho}(\phi,\omega)=-\overline{C_\rho(\omega,\phi)},
  \qquad X_{\overline\rho}=-\overline{X_\rho} .
\]
\end{proposition}

\begin{proof}
With $x \in M$, we have
\[
e^{is \overline{K_\rho}} \ell_{\overline \rho} (x)e^{-is \overline{K_\rho}} = \overline{e^{-is K_\rho} }\ell_{\overline \rho} (x)\overline{ e^{is K_\rho} }
= \overline{e^{-is K_\rho} } \, \overline{ r_{\rho} (x^*)} \, \overline{ e^{is K_\rho} }
= \overline{ r_\rho(\sigma^\phi_{s}(x^*))} =\ell_{\overline \rho}(\sigma^\phi_{s}(x))\, ,
\]
thus $K_{\overline \rho} = - \overline{K_\rho}$.
The definitions of the conjugate actions exchange the left and right covariance relations in \eqref{eq:13}. Conjugation also exchanges the two minimal expectations and reverses the numerator and denominator of the transported spatial derivative. Thus $\overline{D_r(\omega,\phi)}=D_{\ell,\overline\rho}(\phi,\omega)^{-1}$, where $D_{\ell,\overline\rho}$ denotes the left derivative in \eqref{eq:14} for $\overline\rho$. Equation~\eqref{eq:15} and $d(\overline\rho)=d(\rho)$ give the identity for $C_{\overline\rho}$. The one for $X_{\overline\rho}$ follows from \eqref{eq:16}.
\end{proof}

\begin{proposition}
If the offset $X_\rho$ is scalar, there is a unique $\mu_\rho\in\mathbb R$ such that
\begin{align}
  \beta_0 K_\rho&=-\log D_r(\omega,\phi)+\log d(\rho)+\mu_\rho,
     \tag{17}\label{eq:17}\\
  \beta_0 K_{\overline\rho}&=-\log D_{r,\overline\rho}(\phi,\omega)+\log d(\rho)-\mu_\rho .
     \tag{18}\label{eq:18}
\end{align}
Here $D_{r,\overline\rho}$ is the right derivative in \eqref{eq:14} for $\overline\rho$ with the states interchanged.
\end{proposition}

\begin{proof}
Equation~\eqref{eq:17} is \eqref{eq:16} with $X_\rho=\mu_\rho 1$. The conjugation formula gives $X_{\overline\rho}=-\mu_\rho 1$, yielding \eqref{eq:18}.
\end{proof}

\begin{corollary}
For a scalar offset,
\[
  \log d(K_\rho)=\log d(\rho)+\mu_\rho,
  \qquad
  \log d(K_{\overline\rho})=\log d(\rho)-\mu_\rho .
\]
More generally, diagonalize $X_\rho$ on the finite multiplicity spaces and label the resulting irreducible copies by $j$. If $\mu_j$ is the offset and $d_j$ the intrinsic dimension on the $j$-th copy, then
\[
   d(K_\rho)=\sum_j d_j e^{\mu_j},
   \qquad d(K_{\overline\rho})=\sum_j d_j e^{-\mu_j}.
\]
\end{corollary}

\begin{proof}
For a scalar offset, $\eta_r(e^{X_\rho})=e^{\mu_\rho}$. For a projection $p_j\in I_\rho$ onto the $j$-th copy, the restriction of the normalized evolution gives $D_r|_{p_j\mathcal H_\rho}=(d(\rho)/d_j)D_{r,j}$ by \eqref{eq:15}. The projection $p_j$ lies in the centralizer of $\eta_r$, so the restricted spatial derivative is the one for the left state and the compressed functional $\eta_r|_{p_j\ell_\rho(M)'p_j}$. Comparing the two derivatives gives $\eta_r(p_j)=d_j/d(\rho)$. The formula for $d(K_\rho)$ follows by summing $d(\rho)\eta_r(p_j)e^{\mu_j}$ and the conjugation formula reverses each $\mu_j$.
\end{proof}

\begin{corollary}
Suppose finite-index bimodules $\rho_1$ and $\rho_2$ carry modular Hamiltonians with a common state on the intermediate action, the same $\beta_0$, and scalar offsets $\mu_1$ and $\mu_2$. The Hamiltonian induced by the relative tensor product of their modular evolutions has scalar offset $\mu_1+\mu_2$.
\end{corollary}

\begin{proof}
The normalized evolution composes under the relative tensor product \cite[Thm.~2.3]{ref:23}. The scalar factors in the two evolutions multiply to $e^{-it(\mu_1+\mu_2)}$.
\end{proof}

\section{The charged partition function on a common core}
\label{sec:core}

Let $M$ be a type~III factor in standard form. Fix a faithful normal state $\omega$ implemented by a unit vector $\Omega$ in the natural cone. Write $J$ for the modular conjugation and $\omega'$ for the vector state of $\Omega$ on $M'$. Let $\rho\colon M\to M$ be a normal unital endomorphism of finite index. In the DHR application, we assume that the localized transportable sector restricts to such an endomorphism of the chosen local algebra and that the index dimension agrees with the statistical dimension \cite{ref:8,ref:19}. The associated bimodule has left action $\ell_\rho(x)=\rho(x)$ and the same right action $r(x)=Jx^*J$ as the vacuum bimodule. In particular, $r(M)'=M$ in both sectors.

Let $E_\rho\colon M\to\rho(M)$ be the minimal conditional expectation, $\Phi_\rho=\rho^{-1}\circ E_\rho$ the standard left inverse, and $\eta_\rho=\omega\circ\Phi_\rho$. With the left and right reference states both induced by $\Omega$ as above, the symmetrically normalized Hamiltonian $K_\rho=C_\rho/\beta_0$ in \eqref{eq:15} satisfies
\[
 e^{-it\beta_0K_\rho}
 =d(\rho)^{it}\Delta_M(\eta_\rho/\omega')^{it}.
\]
All sectors will be compared in the continuous core $M^{\mathrm c}=M\rtimes_{\sigma^\omega}\mathbb R$ with the trace $\tau$ fixed in Section~\ref{sec:trace}. Izumi's canonical extension $\widetilde\rho$ satisfies \cite[Theorem~2.4 and Proposition~2.5(4)]{ref:15}
\begin{align*}
 \widetilde\rho(x)&=\rho(x) &&(x\in M),\\
 \widetilde\rho(V(t))&=d(\rho)^{it}(D\eta_\rho:D\omega)_tV(t)
 =\bigl(d(\rho)A_{\eta_\rho}\bigr)^{it}
 &&(t\in\mathbb R),\\
 \tau\circ\widetilde\rho&=d(\rho)\tau .
\end{align*}
By \eqref{eq:5}, the second line is $e^{-it\beta_0K_\rho}\otimes\lambda(t)$. Thus if
\[
 L_\rho=\log\bigl(d(\rho)A_{\eta_\rho}\bigr),
 \qquad P_\rho=\mathbf 1_{[0,\infty)}(L_\rho),
\]
then $\widetilde\rho(A_\omega)=d(\rho)A_{\eta_\rho}$ in the sense of spectral calculus, and $P_\rho=\widetilde\rho(P_\iota)$, where $\iota$ denotes the identity sector. In particular $\tau(P_\iota)=1$ and $\tau(P_\rho)=d(\rho)$.

Use the Gibbs generator $G_\rho=\beta_0^{-1}L_\rho$ on this finite corner as in Section~\ref{sec:trace}. This generator is nonnegative on the corner. The lifted generator defined by the convention $e^{-it\beta_0\widehat K_\rho}=e^{-it\beta_0K_\rho}\otimes\lambda(t)$ is $\widehat K_\rho=-\beta_0^{-1}L_\rho$, so the Gibbs generator uses the opposite sign. Trace scaling gives
\[
 Z_\rho(\beta)
 =\tau(P_\rho e^{-\beta G_\rho})
 =d(\rho) Z_\iota(\beta),
 \qquad
 Z_\iota(\beta)=\frac{\beta_0}{\beta_0+\beta}
 \quad(\beta>-\beta_0).
\]
The ratio also follows directly from \eqref{eq:6} with the positive functional $d(\rho)\eta_\rho$.

For a scalar offset $X_\rho=\mu_\rho 1$ in \eqref{eq:16}, the generator is $\beta_0K_\rho=C_\rho+\mu_\rho$. The corresponding core density is then $e^{-\mu_\rho}d(\rho)A_{\eta_\rho}$. If the cutoff is again the nonnegative half-line for the logarithm of this density, \eqref{eq:6} gives
\[
 Z_{\rho,\mu_\rho}(\beta)
 = e^{-\mu_\rho}d(\rho)\,\frac{\beta_0}{\beta_0+\beta}.
\]
This convention moves the cutoff along with the generator. A scalar shift of the energy on a fixed corner leaves the normalized Gibbs density and its entropy unchanged.

For $\beta>0$, set $E=-\partial_\beta\log Z_{\rho,\mu_\rho}$ and $F=-\beta^{-1}\log Z_{\rho,\mu_\rho}$. The energy is $E(\beta)=1/(\beta_0+\beta)$, independent of the sector. The entropy is
\begin{equation}
 S_{\rho,\mu_\rho}(\beta)=\beta(E-F)
 =\frac{\beta}{\beta_0+\beta}
   +\log\!\left(\frac{\beta_0}{\beta_0+\beta}\right)
   +\log d(\rho)-\mu_\rho .
 \tag{19}\label{eq:19}
\end{equation}
Equation~\eqref{eq:9} gives the same entropy formula throughout $\beta>-\beta_0$. At $\beta=0$ it equals the logarithm of the cutoff trace. In the symmetric normalization ($\mu_\rho=0$), the difference from the vacuum entropy is $\log d(\rho)=\tfrac12\log[M:\rho(M)]$, with the minimal index on the right. The comparison uses the same $\tau$ and cutoff prescription for both sectors.

In the setting of DHR gauge reconstruction, the statistical dimension is the dimension of the associated gauge multiplet \cite{ref:2,ref:8}. For a sector carrying the defining representation of $\mathrm{SU}(N)$, the contribution is $\log N$. Comparing the dimension-dependent contributions of sectors carrying defining representations of $\mathrm{SU}(N)$ and $\mathrm{SU}(N')$ gives $\log(N'/N)$. A dynamical interpretation of a change in $N$ would require a model specifying how the two theories or sectors are related; an example where a varying $N$ is accounted for is the AdS/CFT correspondence \cite{ref:Maldacena}. Related appearances of the index in black-hole information are discussed in \cite{ref:29,ref:33}.

\subsection{Rindler wedge example}

Let us consider the example of a Rindler wedge. A similar argument can be in principle applied to black hole spacetimes too, as outlined in \cite{ref:21}. Let $W$ be a right Rindler wedge with $M=\mathcal A(W)$ and let $\Omega$ be the cyclic and separating vacuum vector. Assume wedge duality, $\mathcal A(W')=M'$, the Bisognano--Wichmann property and the hypotheses of the charged wedge theorem \cite[Proposition~3.5]{ref:20}. An irreducible finite-statistics covariant DHR endomorphism localized in a double cone inside $W$ extends normally to $\mathcal A(W)$ with minimal index $d(\rho)^2$.

Choose the orientation of the boost parameter $s$ so that the vacuum satisfies $\Delta_\Omega^{is}=U(\Lambda_W(-2\pi s))$. Write $U_\rho(\Lambda_W(s))=e^{isK_\rho^{\mathrm{boost}}}$ for the charged boost representation. At proper acceleration $a>0$, let $H_\rho=a K_\rho^{\mathrm{boost}}$ and $\beta_0=2\pi/a$, in units with $c=\hbar=k_{\mathrm B}=1$. Charged covariance then gives
\[
 \operatorname{Ad}e^{-it\beta_0H_\rho}\bigl(\rho(x)\bigr)
 =\rho(\sigma_t^\omega(x)),\qquad x\in\mathcal A(W).
\]
The boost cocycle $U_\rho(\Lambda_W(-2\pi t))U(\Lambda_W(-2\pi t))^*$ belongs to $\mathcal A(W)$ \cite[Section~3]{ref:20}. The charged and vacuum actions therefore agree on $M'$, giving
\[
 \operatorname{Ad}e^{-it\beta_0H_\rho}\bigl(r(x)\bigr)
 =r(\sigma_t^\omega(x)),\qquad x\in\mathcal A(W).
\]
With $\eta_\rho=\omega\circ\Phi_\rho$ on $M$, the charged wedge theorem yields
\[
 \beta_0 H_\rho
 =-\log\Delta_M(\eta_\rho/\omega')-\log d(\rho).
\]
Thus the geometric boost fixes the symmetric normalization in \eqref{eq:15}. The resulting core entropy difference is $\log d(\rho)$ under either of the common cutoff prescriptions above.

\section{Conclusions}\label{sec:conclusion}

In this work, we extended the crossed product approach in algebraic quantum field theory to finite-statistics charged sectors. By formulating the construction in terms of Hilbert bimodules, the framework allowed the investigation of thermodynamic quantities associated with charged excitations in type $\mathrm{III}$ observable algebras.

Our main result establishes a precise relation between the thermodynamic properties of a charged sector and those of the vacuum sector. For a localized endomorphism $\rho$ of finite statistical dimension, the corresponding bimodule admits a conjugation-symmetric modular Hamiltonian whose canonical extension to the continuous core makes it possible to compare the charged and vacuum contributions using a common semifinite trace. We have shown that the entropy of the charged sector differs from that of the vacuum one by the chemical potential term $\mu$ and the logarithm of the statistical dimension $d(\rho)$. Equivalently, this quantity is one half of the logarithm of the associated Jones index.

The Rindler wedge provides a particularly illuminating realization of this result. In this setting, the geometric interpretation of modular flow identifies the charged boost generator and supplies the appropriate modular normalization. The resulting entropy relation therefore connects an intrinsic algebraic invariant of the charged sector with a thermodynamic quantity defined through modular theory. In particular, the statistical dimension acquires a direct information-theoretic interpretation: it measures the additional entropy associated with the presence of internal degrees of freedom.

Several questions remain open. A natural direction is to investigate the implications of the entropy formula for more general spacetime regions. Such extensions may further clarify the role of statistical dimension as a measure of the information content of quantum field theoretic charges, such as in (charged) black hole spacetimes. In particular, one could explore whether it plays a role in the AdS/CFT correspondence, where incorporating gravitational corrections may be understood as varying the number of degrees of freedom $N$ in the boundary theory.

\section{Acknowledgements}

P.P. acknowledges support from the INFN Iniziativa Specifica QUAGRAP and from the European COST Actions BridgeQG CA23130, RQI CA23115 and CaLISTA CA21109.

\appendix
\section{Entropy and trace normalization}\label{app:normalization}

This appendix collects a few remarks on entropy, its normalization and its intrinsic relation to relative entropy.

Consider the differential entropy
\begin{equation}\label{differential entropy}
    S_{\rm diff}(f) = - \int f(x) \log f(x) \, {\mathrm d}x.
\end{equation}
Unlike its discrete classical counterpart, Shannon entropy, differential entropy is not necessarily nonnegative. The analogous quantum quantity is the von Neumann entropy, which is also nonnegative. This dependence on normalization is reminiscent of the modular entropy, which can instead be nonpositive \cite{ref:18}. Indeed, in a finite-dimensional setting, if $p_i$ are the eigenvalues of a density matrix on a $d$-dimensional Hilbert space, we have
\begin{equation}\label{entropies}
    S_{\rm vN}(\{p_i\}) = - \sum_{i=1}^{d} p_i \log p_i, \qquad
    S_{\rm mod}(\{p_i\}) = - \sum_{i=1}^{d} p_i \log p_i - \log d.
\end{equation}
Here, the modular entropy is defined with respect to the normalized tracial state, or equivalently the maximally mixed state, whose density matrix is $1/d$. More precisely, if $u_d=\{1/d,\ldots,1/d\}$ denotes the uniform probability distribution, then
\[
S_{\rm mod}(\{p_i\})=-D(\{p_i\}\|u_d)\leq 0,
\]
where $D$ denotes the relative entropy. Thus, the additive term $-\log d$ reflects the normalization of the maximally mixed state, or, equivalently, the choice of normalized trace.

Moreover, we know that the von Neumann entropy of a state restricted to a local region in QFT is generally UV divergent. In contrast, for the vacuum restricted to a wedge algebra, the modular entropy vanishes:
\begin{equation}\label{mod entropy wedge}
    S_{\rm mod} \left( \left. \Omega\right|_{\mathcal{A}(W)} \right)
    = - \langle \Omega, \log \Delta_{\Omega} \Omega \rangle
    = \langle \Omega, K \Omega \rangle
    = 0,
\end{equation}
where $\Delta_{\Omega}$ is the modular operator associated with the pair $(\mathcal A(W),\Omega)$, and $K=-\log\Delta_{\Omega}$ is the corresponding modular Hamiltonian. The last equality follows from the fact that the vacuum is invariant under Lorentz boosts, together with the identification of the wedge modular flow with boosts.

In a finite-dimensional regularization, the von Neumann entropy takes values in $[0,\log d]$, whereas the modular entropy defined above takes values in $[-\log d,0]$. As the dimension $d$ grows, the lower bound on the modular entropy tends to $-\infty$. This makes explicit the normalization shift between the two quantities: in the continuum limit, the von Neumann entropy can diverge, while the modular entropy of the vacuum in \eqref{mod entropy wedge} remains zero. The divergent von Neumann entropy should, however, be understood as the limit of the entropy in a regulated, type-I description. Strictly speaking, the ordinary von Neumann entropy is not intrinsically defined for states on type III von Neumann algebras.

More generally, in finite dimensions, the von Neumann entropy is related to the relative entropy between a state $\rho$ and the normalized tracial state $\tau_d=1/d$ by
\[
S_{\rm vN}(\rho)=\log d-D(\rho\|\tau_d).
\]
Thus, up to an additive normalization, von Neumann entropy can be regarded as the negative relative entropy with respect to the tracial state. This perspective also highlights why the ordinary von Neumann entropy is not directly available in type $\rm III$ von Neumann algebras: such algebras admit no normal tracial state with respect to which this construction could be carried out.

Let us now return to differential entropy. If $x$ is a dimensionful variable, then the probability density has dimensions $[f(x)]=[x]^{-1}$. Consequently, the logarithm in \eqref{differential entropy} formally acts on a dimensionful quantity and must therefore be treated with care. To obtain a dimensionless argument, we should introduce a positive reference density $a$, with $[a]=[x]^{-1}$, and divide $f(x)$ by it before taking the logarithm. This leads us to consider the following reference-dependent quantity:
\[
    S_a(f) \equiv -\int f(x) \log \frac{f(x)}{a} \, \mathrm{d}x.
\]
In general, $S_a(f)$ is simply a reference-dependent entropy-like quantity; it can be identified with the negative of a relative entropy when $a$ is itself a normalized probability density on the domain under consideration. For instance, suppose that $f$ is a normalized probability density supported on an interval $[0,L]$. Choosing $a=1/L$ gives
\[
\int_0^L a\,\mathrm{d}x=1,
\]
so that $a$ is precisely the uniform probability density on this interval. We therefore obtain
\[
    S_{1/L}(f)
    =-\int_0^L f(x)\log\bigl(Lf(x)\bigr)\,\mathrm{d}x
    =-D(f\|a)\leq 0.
\]
In this way, the reference-dependent quantity is expressed directly in terms of relative entropy and its nonpositivity follows from the positivity of relative entropy.

More generally, let $(X,\mu)$ be a measure space with finite, nonzero total measure and let $f$ be a normalized probability density with respect to $\mu$. The uniform probability density on $X$ is then $u_X(x)=\mu(X)^{-1}$. Choosing this as the reference density, we obtain
\[
    S_{\mu(X)^{-1}}(f)
    =-\int_X f(x)\log\bigl(\mu(X)f(x)\bigr)\,\mathrm{d}\mu(x)
    =-D(f\|u_X)\leq 0.
\]

These observations further reinforce the idea that entropy is fundamentally tied to a choice of reference state or reference measure, and that relative entropy is the more general concept \cite{ref:24}. Ordinary entropy can then be understood as a quantity obtained from relative entropy once an appropriate reference has been specified.


\begin{thebibliography}{34}

\bibitem{ref:1}
H. Araki, Relative entropy of states of von Neumann algebras,
\emph{Publ. Res. Inst. Math. Sci.} \textbf{11} (1976), 809--833.

\bibitem{ref:2}
D.~J. Baker, H. Halvorson, and N. Swanson, The conventionality of parastatistics,
\emph{Br. J. Philos. Sci.} \textbf{66} (2015), no.~4, 929--976.

\bibitem{ref:3}
J.~J. Bisognano and E.~H. Wichmann, On the duality condition for a Hermitian scalar field,
\emph{J. Math. Phys.} \textbf{16} (1975), \href{https://doi.org/10.1063/1.522605}{985--1007}.

\bibitem{ref:4}
V. Chandrasekaran, R. Longo, G. Penington, and E. Witten, An algebra of observables for de Sitter space,
\emph{J. High Energy Phys.} \textbf{02} (2023), 082.

\bibitem{ref:5}
A. Connes, \emph{Noncommutative Geometry}, Academic Press, 1994.

\bibitem{ref:6}
A. Connes and C. Rovelli, Von Neumann algebra automorphisms and time-thermodynamics relation in generally covariant quantum theories,
\emph{Class. Quantum Grav.} \textbf{11} (1994), 2899--2918.

\bibitem{ref:7}
J. De Vuyst, S. Eccles, P.~A. Hoehn, and J. Kirklin, Gravitational entropy is observer-dependent,
\emph{J. High Energy Phys.} \textbf{07} (2025), 146.

\bibitem{ref:8}
S. Doplicher, R. Haag, and J.~E. Roberts, Local observables and particle statistics. I,
\emph{Commun. Math. Phys.} \textbf{23} (1971), 199--230.

\bibitem{ref:10}
C.~J. Fewster, D.~W. Janssen, L.~D. Loveridge, K. Rejzner, and J. Waldron,
Quantum reference frames, measurement schemes and the type of local algebras in quantum field theory,
\emph{Commun. Math. Phys.} \textbf{406} (2025), no.~1, 19.

\bibitem{ref:11}
M.~B. Fr\"ob and L. Sangaletti, Petz--R\'enyi relative entropy in QFT from modular theory,
\emph{Lett. Math. Phys.} \textbf{115} (2025), 30.
\href{https://arxiv.org/abs/2411.09696}{arXiv:2411.09696 [math-ph]}.

\bibitem{ref:12}
D. Guido, R. Longo, J.~E. Roberts, and R. Verch, Charged sectors, spin and statistics in quantum field theory on curved spacetimes,
\emph{Rev. Math. Phys.} \textbf{13} (2001), 125--198.

\bibitem{ref:14}
U. Haagerup, M. Junge, and Q. Xu, A reduction method for noncommutative \(L^p\)-spaces and applications,
\emph{Trans. Amer. Math. Soc.} \textbf{362} (2010), 2125--2165.

\bibitem{ref:15}
M. Izumi, Canonical extension of endomorphisms of type III factors,
\emph{Amer. J. Math.} \textbf{125} (2003), 1--56.
\href{https://arxiv.org/abs/math/0104228}{arXiv:math/0104228}.

\bibitem{ref:16}
H. Kosaki, \emph{Type III Factors and Index Theory}, Seoul National University GARC lecture notes, 1998.

\bibitem{ref:17}
J. Kudler-Flam, S. Leutheusser, A.~A. Rahman, G. Satishchandran, and A.~J. Speranza,
Covariant regulator for entanglement entropy: Proofs of the Bekenstein bound and the quantum null energy condition,
\emph{Phys. Rev. D} \textbf{111} (2025), 105001.
\href{https://arxiv.org/abs/2312.07646}{arXiv:2312.07646 [hep-th]}.

\bibitem{ref:18}
R. Longo and E. Witten, A note on continuous entropy,
\emph{Pure Appl. Math. Q.} \textbf{19} (2023), no.~5, 2501--2523.

\bibitem{ref:19}
R. Longo, Index of subfactors and statistics of quantum fields. I,
\emph{Commun. Math. Phys.} \textbf{126} (1989), 217--247.

\bibitem{ref:20}
R. Longo, An analogue of the Kac--Wakimoto formula and black hole conditional entropy,
\emph{Commun. Math. Phys.} \textbf{186} (1997), 451--479.
\href{https://arxiv.org/abs/gr-qc/9605073}{arXiv:gr-qc/9605073}.

\bibitem{ref:21}
R. Longo, The Bisognano--Wichmann theorem for charged states and the conformal boundary of a black hole,
\emph{Electron. J. Differential Equations}, Conf.~04 (2000), 159--164.
\href{http://emis.icm.edu.pl/journals/EJDE/conf-proc/04/l3/longo.pdf}{Proceedings PDF}.

\bibitem{ref:22}
R. Longo, Notes for a quantum index theorem,
\emph{Commun. Math. Phys.} \textbf{222} (2001), 45--96.

\bibitem{ref:23}
R. Longo, On Landauer's principle and bound for infinite systems,
\emph{Commun. Math. Phys.} \textbf{363} (2018), 531--560.
\href{https://arxiv.org/abs/1710.00910}{arXiv:1710.00910 [math-ph]}.

\bibitem{ref:24}
R. Longo, Axioms for relative entropy,
\href{https://arxiv.org/abs/2611.21549}{arXiv:2611.21549 [math.OA]} (2026).

\bibitem{ref:25}
R. Longo and J.~E. Roberts, A theory of dimension,
\emph{K-Theory} \textbf{11} (1997), 103--159.

\bibitem{ref:26}
R. Longo, Index of subfactors and statistics of quantum fields. II. Correspondences, braid group statistics and Jones polynomial,
\emph{Commun. Math. Phys.} \textbf{130} (1990), no.~2, 285--309.

\bibitem{ref:Maldacena}
J. M. Maldacena, The Large N Limit of Superconformal Field Theories and Supergravity, \emph{Adv. Theor. Math. Phys.} \textbf{2} (1998), 231--252.

\bibitem{ref:27}
M. Ohya and D. Petz, \emph{Quantum Entropy and Its Use}, Texts and Monographs in Physics, Springer-Verlag, Berlin, 1993.

\bibitem{ref:28}
D.~N. Page and W.~K. Wootters, Evolution without evolution: Dynamics described by stationary observables,
\emph{Phys. Rev. D} \textbf{27} (1983), \href{https://doi.org/10.1103/PhysRevD.27.2885}{2885--2892}.

\bibitem{ref:29}
P. Palumbo, A QFT information protocol for charged black holes,
\emph{J. High Energy Phys.} \textbf{10} (2026), \href{https://doi.org/10.1007/JHEP10(2026)259}{259}.

\bibitem{ref:31}
M. Takesaki, Conditional expectations in von Neumann algebras,
\emph{J. Funct. Anal.} \textbf{9} (1972), 306--321.

\bibitem{ref:32}
M. Takesaki, \emph{Theory of Operator Algebras}, vols.~I and II, Springer-Verlag, New York and Heidelberg, 2002 and 2003.

\bibitem{ref:33}
J. van der Heijden and E. Verlinde, An operator algebraic approach to black hole information,
\emph{J. High Energy Phys.} \textbf{02} (2025), \href{https://doi.org/10.1007/JHEP02(2025)207}{207}.

\bibitem{ref:34}
E. Witten, Gravity and the crossed product,
\emph{J. High Energy Phys.} \textbf{10} (2022), 008.

\end{thebibliography}
\end{document}